\documentclass[12pt]{article}
\usepackage[a4paper,margin=25mm]{geometry}
\usepackage{lmodern}
\usepackage{graphicx}
\graphicspath{{figures}}
\usepackage{amsmath}
\usepackage{soul}
\usepackage[colorlinks,bookmarks=true,citecolor=blue,linkcolor=red,urlcolor=magenta]{hyperref}

\title{\bfseries Generating the kinetic energy release distribution from a time-of-flight spectrum}
\date{\the\day.\the\month.\the\year}
\author{
Vishnu P\thanks{\href{mailto:vishnu.p@students.iiserpune.ac.in}{vishnu.p@students.iiserpune.ac.in}} and Bhas Bapat\thanks{\href{mailto:bhas.bapat@iiserpune.ac.in}{bhas.bapat@iiserpune.ac.in}}\\
Indian Institute of Science Education and Research Pune\\
Homi Bhabha Road, Pune~411008, India
}

\graphicspath{{figures/}}

\begin{document}

\maketitle
\thispagestyle{empty}

\begin{abstract}
A method to generate the kinetic energy release distribution for two-body dissociation of a molecular ion from the time-of-flight spectrum of the fragment ions is presented. The method is based on a kinematical approach and assumes isotropy of dissociation.  It does not require any simulation or fitting procedures.  The distribution of the magnitude of the momentum of an ion is first generated based on the distribution of the component of momentum along the axis of the time-of-flight spectrometer, which is experimentally determined. The kinetic energy distribution is derived from the momentum distribution algebraically. Finally, the kinetic energy release distribution for the two-body dissociation is generated by employing the fact that in two-body dissociation, the momenta of the two partners are equal and opposite in the centre-of-mass frame. The method is illustrated through the analysis of the dissociation channel \mbox{{CO$_2$}$^{2+}$ $\rightarrow$ CO$^+$+O$^+$} resulting from electron impact on CO$_2$.  The generated distributions are compared with those obtained from full momentum imaging of the same dissociation channel, and a good agreement is seen.
\end{abstract}


\maketitle

\section{\label{sec:int}Introduction}

The properties of multiply-ionized unstable molecular ions have been investigated by obtaining the kinematics of the fragment ions resulting from the dissociation of the molecular ion. The momenta and the kinetic energy (KE) of the fragments help us to examine the properties of the molecular ion as well as the dynamics involved in the dissociation \cite{Yuan_2022,FvonBusch_2001}. The sum of the KE of all fragments, called kinetic energy release (KER), serves as a probe of the potential energy curves or surfaces of the excited molecular ion \cite{Neumann_2010,Wang_2015,Pragya_2012,Vandana_2007a}.

The time-of-flight (ToF) spectrometer is a milestone in the development of experimental techniques for such studies. The invention of the ToF spectrometer with space focusing enhanced the understanding of the momentum distribution of the ions to a great extent, along with identification of the ion species \cite{wiley_1955}. The width and shape of the ToF peak carries information about the distribution of the momentum component of the ion along the axis of the ToF spectrometer. A drawback of the ToF spectrometer is that information about the components of momentum perpendicular to the axis of the spectrometer are not measured.

In recent decades, various imaging techniques that reveal the full momentum or velocity sphere distributions of the fragments have emerged \cite{Ullrich_2003,Eppink_1997}, increasing enormously the amount of detail that be determined experimentally.  Nonetheless, despite its simplicity, the ToF spectrometer remains useful for determining parameters such as the maximum and average values of KE and KER of the fragments \cite{FvonBusch_2001, Bhas_2006,Fainelli_1994}.  It continues to be a versatile instrument for probing the dynamics, especially in the multi-hit mode of operation \cite{Eland_1987a,Eland_1991a}.  Integrating an electron spectrometer with a ToF spectrometer is relatively straightforward and the combined instrument  becomes a powerful tool for gaining high order differential information about the dynamics of multiply charged molecular ions \cite{P_2026, Alberti_2005}. 

Various data analysis techniques have been used to overcome the limitation of measuring only the axial momentum component to obtain the KER distribution from ToF spectra \cite{Fang_2014,Alberti_2005,Ngai_2024}. In general, basis functions of different energies are generated in the time domain via a simulation, and then they are fitted to the obtained ToF distribution for each fragment using different fitting methods. Then, the amplitudes of the basis functions are utilized to generate the KE and KER distributions. Such methods rely significantly on simulations and the fitting of multiple basis functions to the observed ToF peak. The basis functions often overlap, which can create ambiguity in fitting, especially when the resolution and counts are moderate. 

We have developed a method to generate the distribution of KE of ions from the experimentally observed distribution of the axial momentum component, without invoking or fitting basis functions. In addition, the KER distribution for a two-body dissociation channel can be derived using the same approach, incorporating the momentum conservation principle, provided  the ion pair coincidence is established.

The details of the method are described in the next section. Later, as an illustration of the method, the KE distribution of a single ion and the KER distribution of an ion pair generated from experimental ToF spectra. They are compared with the distributions obtained via an imaging technique, where the full momentum is measured experimentally. The description is based on data from electron impact on CO$_2$, but the method can be applied to any collision system, provided the momentum distribution of the ions is isotropic.

\section{\label{sec:met}Details of the method}
The method discussed here for the generation of the KE distribution for a single ion from its ToF distribution considers a single-field space focusing Wiley-McLaren ToF spectrometer \cite{wiley_1955}. If the extraction field is $E$, the momentum component along the spectrometer axis ($P_{||}$) for an ion of mass $m$ and charge $q$ is calculated directly from the measured ToF value as

\begin{equation}
\label{eq_tofpz}
P_{||} = qE(t_0 - t),
\end{equation}
where $t_0$ is the ToF of an ion with $P_{||} = 0$ and is normally the median of the ToF distribution for that ion. 

The transverse component of the momentum ($P_{\perp}$) cannot be obtained from the ToF spectrum. However, under the assumption of isotropy, the distribution of the magnitude of the momentum ($P$) of the ion can be generated as follows.  We consider the distribution to consist of multiple spherical shells of successively smaller radii in momentum space. The number of counts on each sphere is unknown and is to be determined. The radii of the momentum spheres start from $P_{||\text{(max)}}$, reducing in steps of $\Delta P_{||}$, where $P_{||\text{(max)}}$ is the maximum measured value of $P_{||}$, and $\Delta P_{||}$ is the momentum resolution of the spectrometer. The choice of the largest radius of the momentum shell is reasonable, since in a ToF spectrometer ions with initial momentum directed along the ToF axis are guaranteed to be collected at the detector irrespective of the value of $P$.

\begin{figure}
	\centering
	\includegraphics[width=0.4\textwidth]{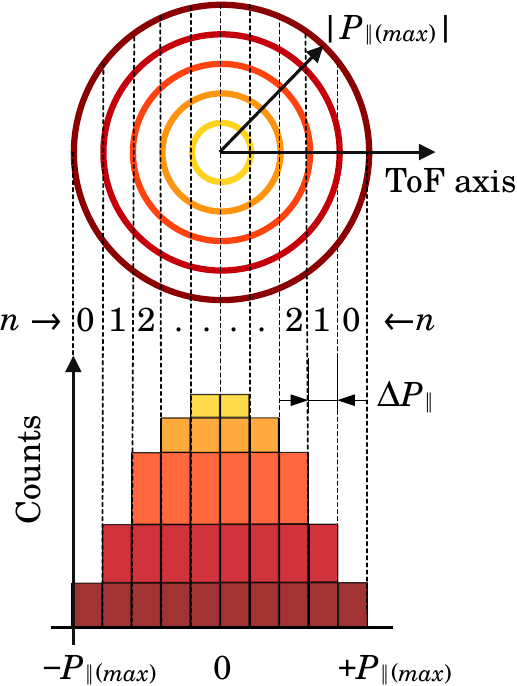}
	\caption{\label{fig:P_dist} Schematic representation of the momentum shells (having isotropy) and the projected $P_{||}$ distribution under a uniform sampling in $\Delta P_{||}$. Indices $n$ are explained in Sec.~\ref{sec:met}.}
\end{figure}

A representation of the momentum shells and the corresponding $P_{||}$ distribution is shown in Fig.~\ref{fig:P_dist}. We label the bins in the experimental distribution of $P_{||}$ with the index $n$, where $n=0$ corresponds to $P_{||\text{(max)}}$. The range of the distribution is assumed to be symmetric around $P_{||} = 0$ and so is the index $n$. Thus, there is a one-to-one correspondence between the shell index and the bin index. For the $m^{\text{th}}$ bin the experimentally obtained counts will have contributions from momentum shells with indices $n\le m$.

To obtain the true counts at each value of $P$, we apply a projection-and-subtraction procedure symmetrically to both the positive and negative hemispheres.  We note, that for the isotropic case, the momentum shell of any radius $P$, when projected on the ToF axis with uniform sampling in $\Delta P_{||}$, gives a flat distribution of $P_{||}$ \cite{McGrath_2018}.

For $n = 0$, counts in the $P_{||}$ bin do not include contributions from any other momentum shell. Hence, these counts are proportional to the area of the segment of the momentum shell of radius $P_{||(max)}$ that gives an axial momentum projection between $P_{||(max)}$ and \mbox{$P_{||(max)}-\Delta P_{||}$} (in the positive hemisphere). The area of the segment is \mbox{$2\pi P_{||(max)}\Delta P_{||}$}. This is also true for the shell at $-P_{||(max)}$ and \mbox{$-P_{||(max)} + \Delta P_{||}$} in the negative hemisphere. So the average of the counts on the $n = 0$ shell in the positive and negative halves is used to calculate the counts per unit area at the momentum value \mbox{$P=P_{||(max)}$}.

The procedure to obtain the counts corresponding to $n = 1,2,\ldots$ shells is as follows. For $n = m$ the contributions of shells with radii \mbox{$P > (P_{||(max)} - m\Delta P_{||})$} are subtracted one-by-one, i.e.\ for indices $n < m$. Subtraction is only carried out if the geometric and field conditions in the spectrometer permit ions with the particular $(P, P_{||})$ combination to reach the detector. The loss of energetic ions emitted in the plane transverse to the spectrometer axis leads to a dip near $P_{||} = 0$. The conditional subtraction method automatically compensates for losses in transmission and minimizes their effect on the generated distribution of $P$. Shells corresponding to \mbox{$P < (P_{||(max)} - m\Delta P_{||})$}  do not contribute.  This leaves the bins with index $n \le m$ free from contributions from any other momentum value. The procedure is repeated for successively increasing values of $m$ until we reach $P_{||} = 0$, to obtain the count per unit area for each $P$ value in the distribution. The counts per unit area are then scaled to the area of each momentum shell.  Thus, the full distribution of the magnitude of the momentum is generated.

The presence of noise and poor statistics can occasionally cause the counts in the generated distribution to become negative. Whenever the generated count goes negative, it is perforce set to zero. If the dip in the $P_{||}$ distribution is severe, the counts at low values of $P$ are likely to have greater errors.

From the generated momentum distribution of the ion, the KE distribution can be found from the relationship $\text{KE}= {P}^2/2m$. Equal bin sizes in the generated distribution of $P$ translate to bin sizes that increase with increasing KE due to the quadratic relationship between $P$ and KE. 

If the recorded ion is from a two-body dissociation channel, then there is a second ion (from the pair) with equal but opposite momentum.  A ToF spectrometer with multi-hit capability will give us the correlated ToF of the two ions, and the $P_{||}$ distributions of the two ions will be anti-correlated.  The distribution of the magnitude of the momentum will be the same for the two ions. Their KER distribution can be obtained from the generated momentum distribution of the individual ion  as the distribution of ${P}^2/2m_1 + {P}^2/2m_2$, where $P$ is the common magnitude of the momentum of the ions, and $m_1$ and $m_2$ are their masses.  Note, however, that even though the experimental data is recorded \emph{event-by-event}, the magnitude of momentum distribution is generated from the \emph{distribution} of $P_{||}$ and not the $P_{||}$ values of individual ions. The KER distribution for the two-body dissociation channel, therefore, cannot be generated from event-by-event momentum values.  However, since the magnitudes of their momenta are equal, the sum of their KE, carried out bin-by-bin, is reasonably accurate.

It is important to note that, similar to the KE distribution, the generated KER distribution also has bin sizes that increase with increasing KER. As a result, minor features, especially at high KER values, will be suppressed in the derived KER distribution. However, the major features and the average KER can be obtained.

\section{\label{sec:res}Illustration of the method}

To illustrate the method, we consider the two-body ionic fragments CO$^+$ and O$^+$ resulting from the dissociation of {CO$_2$}$^{2+}$ created by electron impact on CO$_2$. The data were obtained in an experiment based on ToF spectrometry combined with ion imaging, so that full vector momentum distributions of all ions are experimentally available. We generate the KE and KER distributions from the ToF data alone and then, for verification of the method, the generated KE and KER distributions are compared with the distributions directly obtained from the experimentally observed momentum spectra.

\subsection{Experimental Setup}

The experiment is performed with the setup described elsewhere \cite{Vandana_2006}. It consists of a single-field Wiley-McLaren ToF spectrometer \cite{wiley_1955} with a multi-hit-capable, position-sensitive detector. The spectrometer consists of an extraction region of length 110~mm and a drift region of 220~mm length. The electron beam of tunable energy is directed to collide with the target gas jet in the virtual ground plane in the spectrometer. The uniform electric field guides the ions towards an ion detector, which is a pair of microchannel plates of diameter 80~mm in chevron configuration, and the electron is detected with another pair of microchannel plates of diameter 40~mm. The ion detector, which has a delay-line anode, is operated in imaging mode, so that the momentum component transverse to the ToF axis can be determined using the position of arrival of the ions on the detector.  The electron signal starts the time-to-digital converter, while the ion signals stop the time-to-digital converter with multi-hit operation.

For the current analysis we have used data acquired under two different spectrometer conditions for the same dissociation process in CO$_2$. Case-I is 1.3~keV electron impact with an extraction field of 60~V/cm; Case-II is 4.3~keV electron impact with an extraction field of 120~V/cm. Experiments were conducted with different extraction fields to enable a verification of the efficacy of the proposed method under different conditions. 

The major advantage of having a higher extraction field is better transmission of ions to the detector, especially the high energy fragment ions. Loss of energetic ions can be falsely attributed to an anisotropy in the momentum distribution in such a ToF spectrometer \cite{Pandey_2014}.  Using the technique described in \cite{Pandey_2014} we have corrected the $P$, KE and KER distributions obtained directly from the experimental vector momentum distributions for Case-I, where the extraction field is weaker.  Such correction is not needed for Case-II.
 
Higher extraction fields make it difficult to manoeuvre a relatively low energy electron beam, so a higher energy beam is chosen in the second case. The fragmentation data are expected to be nearly the same for the two impact energies considered here, and using the data from the two cases for comparison with the proposed generation method is valid, based on the following points.  The partial ionization cross-sections for singly charged fragment ions from CO$_2$, produced by electron impact, shows negligible sensitivity to the impact energy over the range considered here. Additionally, the cross-sections for different ion species show gradual but similar changes in this energy regime \cite{Tian_1998, Pal_1999}. Furthermore, currently available studies of two-body dissociation dynamics of {CO$_2$}$^{2+}$ created at 1.3~keV \cite{Vandana_2007a} and 12~keV \cite{Pragya_2012} impact energies show no significant difference in the dissociation dynamics.

\begin{figure*}
	\centering
	\includegraphics[width=0.75\textwidth]{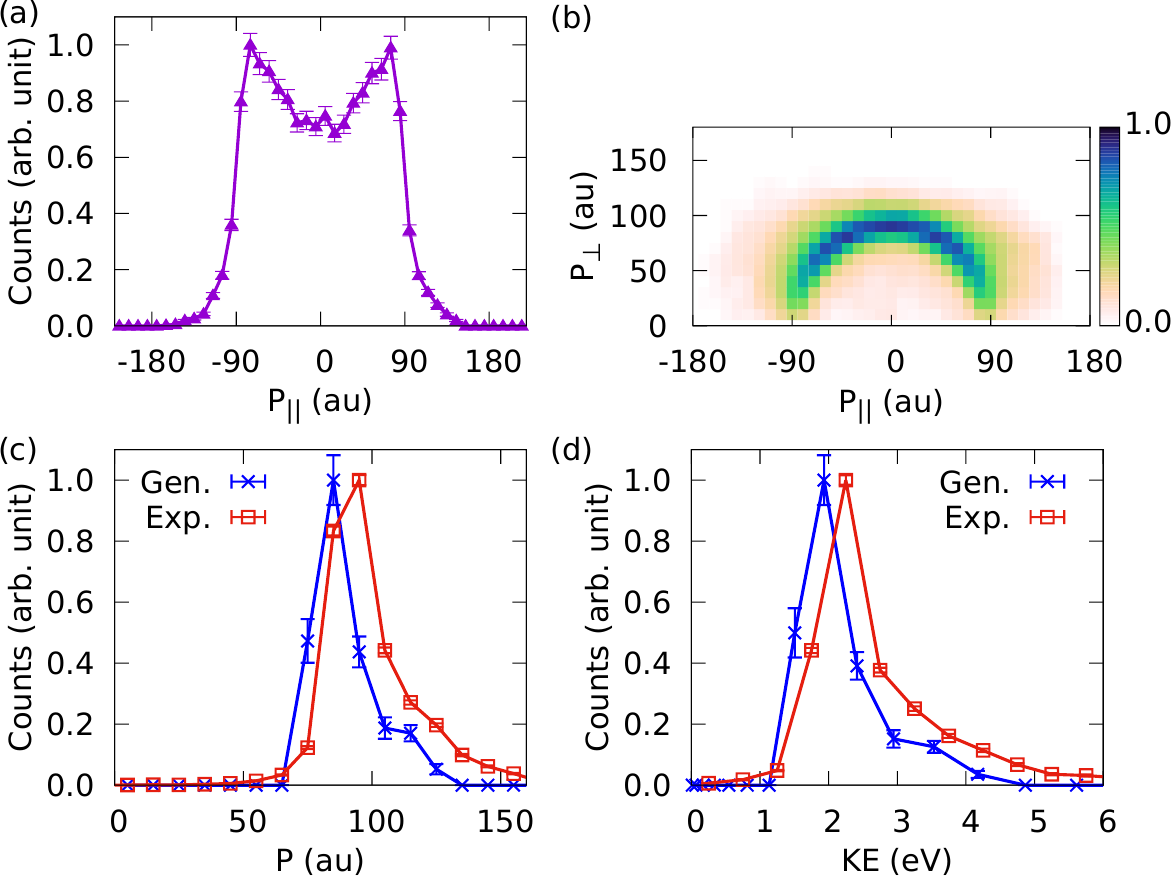}
	\caption{\label{fig:COpPzKE60} For Case-I. (a) The experimentally obtained axial component of the momentum of the CO$^+$ ion from the ToF data and and (b) 2-D map of its transverse and axial momentum components, using the imaging mode. (c, d) The distributions of the magnitude of $P$ and KE of CO$^+$ generated using the proposed method, labelled `Gen.' and compared with the experimentally determined distributions, labelled `Exp.'. The counts scale is normalized to the peak in all panels. For (d), owing to the variable bin size, the $y$-axis scale is set as counts divided by the bin width before normalization. Error bars are statistical.}
\end{figure*}

\begin{figure*}
	\centering
	\includegraphics[width=0.75\textwidth]{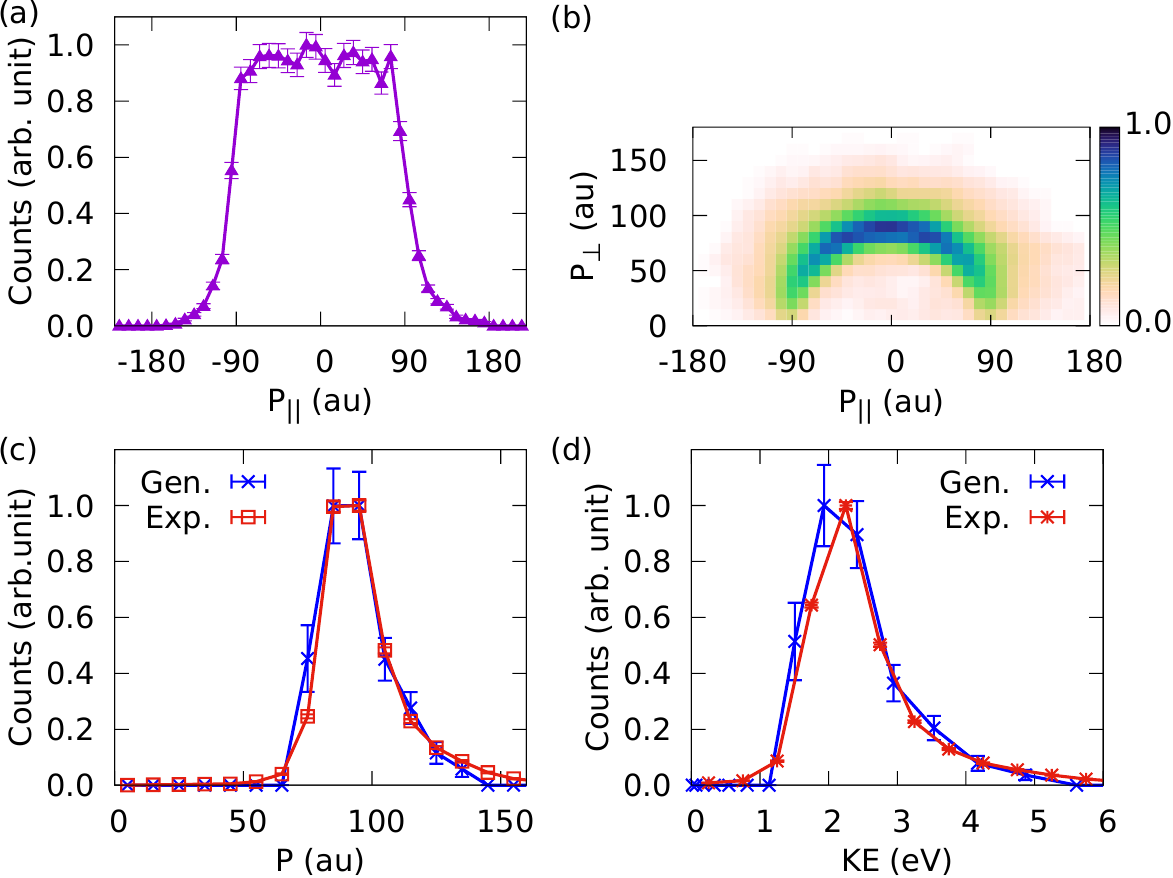}
	\caption{\label{fig:COpPzKE120} Same as in Fig.~\ref{fig:COpPzKE60} but for Case-II.}
\end{figure*}

The experimentally obtained distributions of the momentum components of CO$^+$ in the centre-of-mass frame of {CO$_2$}$^{2+}$ are shown for Case-I and Case-II in Fig.~\ref{fig:COpPzKE60}(a),(b) and Fig.~\ref{fig:COpPzKE120}(a),(b) respectively.  $P_{||}$ values are obtained from the ToF data alone, while the imaging data gives the $P_{\perp}$ values. The dip in the $P_{||}$ distribution of CO$^+$ in Case-I is because of the loss of highly energetic ions emitted perpendicular to the ToF axis, since the extraction field is not strong enough to guide those ions towards the detector. The maximum energy of the ions for which the spectrometer collection is lossless is around $4.8~\text{eV}/q$ in Case-I, while loss-less collection up to around $9.8~\text{eV}/q$ is assured in Case-II. The dip near $P_{||} = 0$ disappears in this case. In both cases, the ($P_{||}$,$P_{\perp}$) distribution of CO$^+$ shows mainly a single intense semicircle, indicating a single peak (near 90~au) in the distribution of the magnitude of the momentum.

\subsection{Generated distributions}

\subsubsection*{$P$ and KE distributions}
The generated distribution of $P$ and the distribution obtained experimentally via full momentum imaging are shown for the two cases in Fig.~\ref{fig:COpPzKE60}(c) and Fig.~\ref{fig:COpPzKE120}(c).  The KE distribution generated from $P_{||}$ and the KE distribution obtained directly by measuring all the momentum components are shown for the two cases in Fig.~\ref{fig:COpPzKE60}(d) and Fig.~\ref{fig:COpPzKE120}(d). Even though the bin sizes in the `Gen.' histogram for KE are non-uniform (for reasons explained earlier) while the `Exp.' histogram for KE has uniform bin size, the differences are minor in the present regimes, and a cross-comparison of the distributions obtained by the two methods is feasible.

The agreement between the generated and experimental histograms for $P$ and KE is better in Case-II than in Case-I.  At lower extraction field, ions with large $P_{\perp}$ are likely to be lost in transport to the detector.  This results in a dip in the distribution of $P_{||}$ at $P_{||}=0$, signifying incomplete collection.  When complete collection is not ensured, extrapolating the complete 4$\pi$ shell intensity from a small sample of the momentum sphere can lead to errors in the distribution of $P$, especially when the counting statistics are not very good. We note that the $P_{||}$ distribution for Case-II does not show the dip, which indicates complete collection of energetic fragments, and the overall agreement between the generated distribution and imaging based distribution for $P$ is very good indeed. We have verified that the distribution of all three cartesian components of $P$ for Case-II are identical.  This supports not only the assumption of isotropy, but also the point about complete collection.

\subsubsection*{KER Distribution}
In the data being considered we have the dissociation channel \makebox{{CO$_2$}$^{2+}$ $\rightarrow$ CO$^+$ + O$^+$}.  The momentum components of O$^+$ will be the exact opposite of the components of CO$^+$, event-by-event, since the two ions are from a two-body dissociation.  Hence, the distributions for O$^+$ are not shown separately. 

\begin{figure}
	\centering
	\includegraphics[width=0.4\columnwidth]{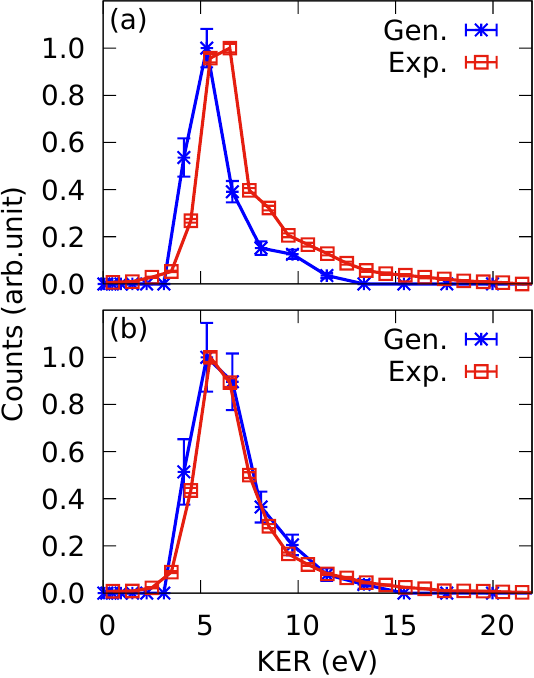}
	\caption{\label{fig:KERD} KER distribution for the two-body dissociation channel CO$^+$, O$^+$ (a) for Case-I and  (b) Case-II. `Gen.' stands for the curve generated by the method developed here using only ToF data and `Exp.' refers to the curve obtained from experimentally measured full momentum vectors. The counts scale is counts divided by bin width, normalized to the peak. Error bars are statistical.}
\end{figure}

The generated KER distribution is shown in Fig. \ref{fig:KERD} for the two cases considered. The generated distributions match the ones obtained via full momentum imaging, especially for Case-II, where the higher extraction field ensures a more accurate $P_{||}$ distribution. In Case-I the inaccuracy of the $P_{||}$ distribution gives rise to small deviations from the distribution obtained via full momentum imaging with corrections according to \cite{Pandey_2014}. 

\section{Conclusions}\label{sec:con}

A normal ToF spectrometer is capable of giving the axial component of the momentum directly from the measured ToF value, and does not permit obtaining the KE distribution or the KER distribution directly from the experiment. We have developed a method for generating the KE distribution of a single ion and the KER distribution of two-body dissociation from ToF spectra, under the assumption of isotropic momentum distribution of the detected ions. 

The method does not involve any complex simulation or fitting of different functions to the experimentally obtained distributions. It is based on a kinematical approach. The distribution of the magnitude of momentum of the ion is generated first by a projection-and-subtraction method and then the KE distribution is generated by a coordinate transformation. 

The method is extended to generate the total KER distribution of a two-body dissociation channel, taking into account momentum conservation. The KER distribution obtained through this method will have a varying bin size; it increases as the KER value increases. As a result, minor features in the high KER region may be suppressed. However, the major features can be addressed robustly.

The method is illustrated by considering the two-body dissociation of {CO$_2$}$^{2+}$ into CO$^+$ and O$^+$ ions. The generated distributions are compared with those obtained via full momentum imaging. The major features of the KE and KER distributions generated with the new method show a reasonable match with those obtained directly from experiments using the imaging technique. Even though the method is illustrated with an electron impact case, it can be used for any system in which the isotropy of the momentum distribution is assured.
 
\section*{Acknowledgements}
The authors thank Dr Vandana Sharma for sharing the data for electron impact on CO$_2$ at 1300~eV. Vishnu P acknowledges the award of a fellowship from the Council of Scientific and Industrial Research, India, and the \mbox{Dr.\ V. S. Patankar} dissertation fellowship from the Department of Physics, IISER Pune.

\bibliographystyle{alphaurl}
\bibliography{cas-refs}

\end{document}